\documentclass[11pt,a4paper]{article}
\usepackage[a4paper,left=2.3cm,right=2.3cm,top=2.3cm,bottom=2.5cm]{geometry}
\usepackage{fontspec}
\defaultfontfeatures{Ligatures=TeX}
\usepackage{amsmath}
\usepackage{unicode-math}
\usepackage{polyglossia}
\setdefaultlanguage{english}
\usepackage{microtype}
\usepackage{graphicx}
\usepackage{float}
\usepackage{longtable,booktabs,array,calc,etoolbox}
\usepackage{xcolor}
\definecolor{linkblue}{HTML}{1F4E79}
\usepackage[hidelinks]{hyperref}
\hypersetup{colorlinks=true, linkcolor=linkblue, urlcolor=linkblue, citecolor=linkblue,
  pdftitle={The CDS–Bond Basis in Mature Markets and Implications for Russia},
  pdfauthor={Egor S. Galkin},
  pdflang={en}}
\usepackage{bookmark}
\providecommand{\tightlist}{\setlength{\itemsep}{0pt}\setlength{\parskip}{0pt}}

\AtBeginEnvironment{longtable}{\small}
\makeatletter
\patchcmd{\LT@start}{\global\@colroom\@colht}{}{%
\long\def\LT@output{%
  \ifnum\outputpenalty <-\@Mi
    \ifnum\outputpenalty > -\LT@end@pen
      \LT@err{floats and marginpars not allowed in a longtable}\@ehc
    \else
      \setbox\z@\vbox{\unvbox\@cclv}%
      \ifdim \ht\LT@lastfoot>\ht\LT@foot
        \dimen@\pagegoal
        \advance\dimen@\ht\LT@foot
        \advance\dimen@-\ht\LT@lastfoot
        \ifdim\dimen@<\ht\z@
          \setbox\@cclv\vbox{\unvbox\z@\copy\LT@foot\vss}%
          \@makecol
          \@outputpage
          \global\@colroom\@colht \global\advance\@colroom-\ht\LT@foot
          \global\vsize\@colroom
          \setbox\z@\vbox{\box\LT@head}%
        \fi
      \fi
        \unvbox\z@\box\ifvoid\LT@lastfoot\LT@foot\else\LT@lastfoot\fi
    \fi
  \else
    \setbox\@cclv\vbox{\unvbox\@cclv\copy\LT@foot\vss}%
    \@makecol
    \@outputpage
    \global\@colroom\@colht \global\advance\@colroom-\ht\LT@foot
    \global\vsize\@colroom
    \copy\LT@head\nobreak
  \fi}
}{}
\newcommand{\tblguard}[1]{\par\penalty-100 \begingroup\@tempdima=#1\relax \@tempdimb=\pagegoal
  \advance\@tempdimb-\pagetotal \ifdim\@tempdima>\@tempdimb \break\fi\endgroup}
\renewcommand{\fnum@figure}{\textbf{Figure~\thefigure}}
\long\def\@makecaption#1#2{\vskip 6pt{\small #1. #2\par}\vskip 2pt}
\makeatother
\newcommand{\panel}[1]{\textbf{\small (#1)}}
\title{\Large\bfseries The CDS--Bond Basis in Mature Markets\\ and Implications for Russia}
\author{Egor S. Galkin\\ \small Nyquist Research}
\date{\normalsize Empirical article}
\begin{document}
\maketitle
\vspace{-1.5em}
\section*{Abstract}

We estimate the CDS--bond basis, its determinants, the allocation of price discovery between the CDS and bond markets, the response to news, and the effectiveness of a CDS hedge on a panel of non-financial issuers from the US (USD contracts, No Restructuring (XR) clause) and Europe (EUR, Modified-Modified Restructuring (MM) clause) over 2020--2026: the panel contains 51 issuers and 191 bonds, and the main regression uses 50 issuers, 186 bonds and 31,187 bond-weeks. There are five main results. (1) The sign of the basis depends on the choice of the risk-free curve. Against the swap curve the median basis is −44 bp in the US and −3 bp in Europe, where it was positive in 2020--2023 and changed sign from +26 bp in 2022 to −17 bp in 2024; against government bonds it is negative in both regions in every year (−22 and −31 bp). (2) Bond illiquidity lowers the basis: +1 bp of bond bid--ask → −0.78 bp of basis (t = −3.9), but this result disappears in the specification without vendor interpolation of CDS, where CDS liquidity becomes significant (+1.82, t = 4.0). (3) The CDS market leads price discovery: the median Gonzalo--Granger share is 1.03 and the Hasbrouck share 0.67; CDS leads for 70--83 \% of issuers, and the result is robust at weekly frequency. (4) CDS reacts to idiosyncratic news faster than bonds, and this lead is of similar size for negative and positive news; the asymmetry hypothesis is not confirmed. (5) A CS01-neutral hedge reduces the variance of credit P\&L by 45 \%, ES95 by 33 \% and maximum drawdown by 40 \%, but consumes almost all of the credit carry: the return falls from +97 to −7 bp per year. Three extensions of the analysis add three more results. (6) Result (2) is robust to a bootstrap by issuer (95 \% CI {[}−1.16, −0.31{]}), and its weakening in the ``clean'' specification is mostly explained by the move to a smaller subsample. (7) For financial issuers, the co-movement of CDS and bonds is almost entirely systematic, and a CDS hedge of an individual bank reduces risk less effectively (variance −34 \% versus −45 \%). (8) In the offshore Russian market in 2010--2022, after the 2018 sanctions the Gazprom and VEB.RF Eurobonds cheapened relative to CDS by 28--90 bp, the sovereign shows no such shift, and after 24 Feb 2022 the sovereign CDS rose ninefold within 10 days. We use these estimates as a quantitative benchmark for the Moscow Exchange CDS market, which is currently in the testing stage.

\medskip
\noindent\textbf{JEL classification:} G12, G13, G14, G15.

\section{1. Introduction}

The central difficulty in studying the Russian CDS market is that there is not yet a trading history of CDS on Russian issuers suitable for econometrics: the Moscow Exchange CDS market is still in the testing stage. This article solves the part of the problem that can be solved now: the models and hypotheses formulated in advance for the Russian market (§3.3--3.4) are estimated on markets where CDS have traded for a long time. The result is a set of numerical benchmarks (the level and sign of the basis, the contribution of liquidity, the allocation of price discovery, the economics of the hedge) against which the Russian market can later be compared.

The work builds on studies of the basis and of price discovery between the CDS and bond markets (Blanco, Brennan \& Marsh, 2005; Zhu, 2006; Norden \& Weber, 2009; Fontana \& Scheicher, 2016; Bai \& Collin-Dufresne, 2019), on the literature on liquidity premia in credit spreads and CDS (Longstaff, Mithal \& Neis, 2005; Bongaerts, de Jong \& Driessen, 2011; Nashikkar, Subrahmanyam \& Mahanti, 2011; Friewald, Jankowitsch \& Subrahmanyam, 2012) and on the model of margin constraints on arbitrage (Gârleanu \& Pedersen, 2011). It differs from the classical studies of the basis in three respects. First, the 2020--2026 period covers the regime after the reform of clearing and contract standardization, the COVID-19 shock, the 2022--2023 rate-hiking cycle and the market shocks of 2025. Second, we explicitly show how the sign of the basis depends on the choice of benchmark curve; when the study was planned, this question was posed only theoretically, and here it receives a quantitative answer. Third, we evaluate the hedge with actual CDS bid--ask spreads rather than assumed ones.

\textbf{On the nature of the conclusions.} All hypotheses (H1--H8, §3.4) were formulated in the research plan before the data were obtained; the rules for selecting issuers and bonds were fixed before the spreads were inspected. We report results that contradict the hypotheses on a par with confirming ones. In one case (the event study, §4.5) the initial version of the analysis contained a date-matching defect; we present the corrected version and explain the discrepancy.

\section{2. Data and sample}

\subsection{2.1 Sources}

The analysis uses daily market quotes for CDS, bonds and equities, together with instrument reference data (Table~1).

\tblguard{7\baselineskip}
\textbf{Table 1.} Data sources.

{\def\LTcaptype{none} 
\begin{longtable}[]{@{}
  >{\raggedright\arraybackslash}p{(\linewidth - 6\tabcolsep) * \real{0.2500}}
  >{\raggedright\arraybackslash}p{(\linewidth - 6\tabcolsep) * \real{0.2500}}
  >{\raggedright\arraybackslash}p{(\linewidth - 6\tabcolsep) * \real{0.2500}}
  >{\raggedright\arraybackslash}p{(\linewidth - 6\tabcolsep) * \real{0.2500}}@{}}
\toprule\noalign{}
\begin{minipage}[b]{\linewidth}\raggedright
Block
\end{minipage} & \begin{minipage}[b]{\linewidth}\raggedright
Source
\end{minipage} & \begin{minipage}[b]{\linewidth}\raggedright
Variables
\end{minipage} & \begin{minipage}[b]{\linewidth}\raggedright
Frequency
\end{minipage} \\
\midrule\noalign{}
\endhead
\bottomrule\noalign{}
\endlastfoot
CDS 5Y & \texttt{=MG} composite, senior unsecured & mid spread, bid/ask spread, number of contributors (\texttt{COMP\_DEPTH}), recovery, CDS DV01 & daily \\
Bonds & quotes by issue & Z-spread, ASW, OAS, spread to benchmark (G-spread), bid/ask prices, modified duration, CDS interpolated to the bond's maturity (\texttt{INT\_CDS}) & daily \\
Equity & issuer's primary listing & closing price & daily \\
Metadata & reference data on CDS, bonds and equities & clause, sector, country, coupon, maturity, amount outstanding & --- \\
\end{longtable}
}

\subsection{2.2 Issuer selection (fixed before inspecting spreads)}

\begin{enumerate}
\def\labelenumi{\arabic{enumi}.}
\tightlist
\item
  Universe: all 5Y CDS of the \texttt{=MG} composite on senior unsecured debt: 517 US issuers (USD, No Restructuring (XR) clause: restructuring is not a credit event) and 455 European ones (EUR, Modified-Modified Restructuring (MM) clause: restructuring is a credit event, with a limit on the maturity of deliverable obligations).
\item
  Financial companies (banks and other financials) and subsidiary entities are excluded, so that the fundamental and market variables refer to the same legal entity as the CDS. Financial companies are analyzed separately in §4.8.
\item
  Ranking by how often the instrument is accessed (a proxy for market attention), at most 8 issuers per sector: 40 US and 40 European issuers.
\end{enumerate}

\subsection{2.3 Bond selection (fixed before inspecting spreads)}

Plain-vanilla fixed coupon; senior unsecured; no conversion or amortization; currency equal to the CDS currency; outstanding; issued before 31 Dec 2024; maturity 2027--2036; amount outstanding \ensuremath{\geq} USD 400 million equivalent; up to 5 issues per issuer, one per maturity quintile (the largest by amount). Observations with remaining maturity outside 2--10 years are excluded.

\tblguard{10\baselineskip}
\subsection{2.4 Sample attrition}

\textbf{Table 2.} Issuer attrition by selection step.

{\def\LTcaptype{none} 
\begin{longtable}[]{@{}ll@{}}
\toprule\noalign{}
Step & Issuers \\
\midrule\noalign{}
\endhead
\bottomrule\noalign{}
\endlastfoot
Selected & 80 \\
Have bonds satisfying the rules of §2.3 & 57 \\
Have Z-spread and \texttt{INT\_CDS} history & 51 \\
Main panel (Model A, all regressors available) & 50 \\
\end{longtable}
}

The attrition of 23 issuers at the second step is not random: they have no fixed-coupon senior unsecured issues in the CDS currency with maturity in 2027--2036 and an amount outstanding of \ensuremath{\geq} 400 million. This tilts the sample toward large borrowers with well-developed curves; the conclusions should be attributed specifically to them.

\tblguard{11\baselineskip}
\subsection{2.5 Descriptive statistics}

\tblguard{7\baselineskip}
\textbf{Table 3.} Medians over bond-weeks (CDS: over issuer-weeks).

{\def\LTcaptype{none} 
\begin{longtable}[]{@{}lll@{}}
\toprule\noalign{}
& US & Europe \\
\midrule\noalign{}
\endhead
\bottomrule\noalign{}
\endlastfoot
Issuers in the panel & 28 & 23 \\
Bonds & 109 & 82 \\
Bond-weeks & 21,947 & 15,783 \\
CDS 5Y, bp (median / 90th percentile) & 47.9 / 108.5 & 63.8 / 161.0 \\
CDS bid--ask, bp & 5.5 & 5.3 \\
Number of CDS contributors & 55 & 46 \\
5Y bond Z-spread, bp & 103.7 & 65.0 \\
Bond bid--ask, bp of yield & 5.1 & 7.2 \\
Remaining maturity, years & 6.3 & 5.9 \\
Modified duration & 5.4 & 5.3 \\
Basis to the swap curve (Z), bp & −44.2 & −2.9 \\
Basis to government bonds, bp & −21.8 & −31.3 \\
Share of bond-weeks with a negative basis (to the swap curve) & 92 \% & 54 \% \\
\end{longtable}
}

\subsection{2.6 Data properties discovered that affect the design}

\begin{itemize}
\tightlist
\item
  \textbf{Only 5Y is a dense point of the CDS curve.} The 3Y and 7Y history is unavailable on the \texttt{=MG} composite, and 10Y is sparse. Maturity matching is therefore done in two ways (§3.2).
\item
  \textbf{The US CDS history under the XR clause starts in September 2020}, the European one in 2008; the main period is 2021--2026.
\item
  \textbf{Matured bonds are not available in the data.} The panel consists of bonds outstanding today, so at early dates their remaining maturities are longer (survivorship bias at the issue level, but not at the issuer level).
\item
  \textbf{Agency ratings are unavailable}; the rating as a regressor is replaced by market risk measures (equity volatility).
\item
  \textbf{The vendor basis is reproduced exactly.} The \texttt{INT\_BASIS} field coincides with \texttt{INT\_CDS\ −\ ZSPREAD} (median discrepancy 0.00 bp over 190,794 bond-days), that is, the vendor uses the same sign convention as this article: \emph{Basis = CDS − BondSpread} (§3.1).
\end{itemize}

\subsection{2.7 Cleaning}

Removed: outlier spikes (Z-spread change \textgreater{} 40 bp with an immediate reversal; 186 observations), Z-spread \ensuremath{\leq} −50 bp (18), observations with an unchanged price (1.2 \%). Negative Z-spreads above −50 bp are retained: for the highest-quality issuers (for example, AAA), the spread to the SOFR swap curve can be below zero when US swap spreads are negative. The main frequency is weekly (Wednesdays), which also removes holiday artifacts of the curves. The basis and liquidity variables are winsorized at the 0.5th and 99.5th percentiles.

\section{3. Methodology}

\subsection{3.1 Definitions}

The basis is defined as \(\text{Basis} = \text{CDS} - \text{BondSpread}\), where both quantities are in basis points and refer to a comparable maturity. The CDS spread is the annual protection premium in bp of notional; the Z-spread is the constant spread over the swap curve at which the discounted cash flows of the bond equal its price. A negative basis means that the bond pays a larger spread than protection on the same risk costs (buying the bond together with protection is the negative basis trade); a positive basis means that protection is more expensive than the compensation for the same risk in the bond. Without frictions the CDS spread equals the spread of the issuer's floating-rate note over the risk-free rate (Duffie, 1999), so the basis is zero. The main measure of the bond spread is the Z-spread to the swap curve as given in the raw series (across all 191 bonds the \texttt{ZSPREAD} field differs from the issue's swap spread by 1.6 bp at the median and from the spread to government bonds by 26.1 bp, that is, it is measured against the swap curve). Alternatives: the spread to government benchmark bonds (\texttt{BMK\_SPD}) and the asset-swap spread.

\subsection{3.2 Maturity matching}

\textbf{At the bond level:} \(\text{Basis}_{b,t} = \text{CDS}_{i}(T_b) - Z_{b,t}\), where \(\text{CDS}_i(T_b)\) is the issuer's CDS interpolated by the data vendor to the bond's maturity. \textbf{At the issuer level:} the 5Y CDS of the \texttt{=MG} composite is compared with a ``constant 5-year maturity'' Z-spread obtained by linear interpolation between the two nearest bonds with remaining maturity on either side of 5 years (67 \% of issuer-days) or from the nearest bond within ±1 year (33 \%). The \textbf{``clean'' specification} (robustness): bonds with remaining maturity of 4--6 years against the 5Y CDS directly, without vendor interpolation.

\subsection{3.3 Models}

\begin{itemize}
\tightlist
\item
  \textbf{Model A: determinants of the basis.} \(\text{Basis}_{b,t} = \beta_1 \text{BA}^{bond}_{b,t} + \beta_2 \text{BA}^{cds}_{i,t} + \beta_3 \ln \text{Depth}_{i,t} + \beta_4 \sigma^{eq}_{i,t} + \alpha_b + \gamma_t + \varepsilon_{b,t}\). Bond fixed effects (nested within issuer effects) and week fixed effects; standard errors are clustered by issuer and week (Petersen, 2009). Duration and issue size are absorbed by the bond and week effects. A separate model is estimated for \(|\text{Basis}|\) (H4).
\item
  \textbf{Model B: co-movement.} \(\Delta\text{CDS}_{i,t} = \beta\,\Delta Z^{5Y}_{i,t} + \alpha_i\,(+\gamma_t) + \varepsilon\), weekly changes.
\item
  \textbf{Model C: price discovery.} For each issuer with \ensuremath{\geq} 400 daily observations: the Johansen test, a VECM with lags chosen by AIC (\ensuremath{\leq} 8), the Gonzalo--Granger share (Gonzalo \& Granger, 1995) \(GG_{CDS} = \alpha_{bond}/(\alpha_{bond}-\alpha_{CDS})\) and the midpoint of the Hasbrouck (1995) information-share bounds. Robustness: weekly data.
\item
  \textbf{Model D: event study.} Events are idiosyncratic equity moves: the daily return minus the cross-sectional median of \ensuremath{\leq} −7 \% (negative) or \ensuremath{\geq} +7 \% (positive), at most once per 30 days per issuer. The abnormal spread change is the change minus the regional median on the same day. The window is [−5, +10] trading days, normalized to day −1; a bond spread observation no more than 3 days from the event is required. Events are defined by equity moves rather than by rating announcements as in Hull, Predescu \& White (2004).
\item
  \textbf{Model E: hedge.} An equal-weighted portfolio of ``5Y bond'' positions across issuers, rebalanced weekly. Credit P\&L per unit of notional (interest-rate risk is assumed hedged): \(r^{bond} = Z_{t-1}/52 - D\,\Delta Z_t\); the protection buyer's P\&L: \(r^{cds} = -\text{CDS}_{t-1}/52 + \text{RPV01}_{t-1}\,\Delta\text{CDS}_t\). The CS01-neutral notional is \(h = D/\text{RPV01}\), \(D = 4.52\) (the median duration of bonds with 4--6 years to maturity), with RPV01 taken from the CDS DV01. Costs: half of the actual CDS bid--ask on each changed notional. \textbf{Assumptions:} initial margin of 2 \% of notional, funding rate of 4 \% per year.
\end{itemize}

\subsection{3.4 Hypotheses}

The hypotheses were formulated for the Russian CDS market before the data were obtained; the signs refer to the basis as defined in §3.1. In mature markets we test H1, H3, H4 and H6. For H2 and H7, which are predictions about the early Russian market, mature markets provide a benchmark. H5 cannot be tested for lack of margin data on individual CDS, and H8 in its original form (onshore versus offshore) requires ruble CDS, which did not exist before the launch on the Moscow Exchange; we test a weakened form of H8 in §4.9. The results are summarized in Table~17 (§5).

\begin{itemize}
\tightlist
\item[H1.] The CDS spread and the bond spread are positively related; in the cointegration representation the vector is close to (1, −1).
\item[H2.] The basis is systematically different from zero and positive in the early period of the Russian market.
\item[H3.] CDS reacts to negative news faster than bonds; for positive news this lead is weaker.
\item[H4.] Bond illiquidity increases the absolute value of the basis.
\item[H5.] An increase in the initial margin on CDS raises the CDS spread and the basis.
\item[H6.] A CDS hedge reduces the tail risk of the portfolio, but once costs are included the full hedge does not pay for itself out of the credit spread income.
\item[H7.] In the early Russian market, bonds lead price discovery.
\item[H8.] The basis widens as segmentation between the onshore and offshore markets increases.
\end{itemize}

\begin{figure}[tbp]
\centering
\panel{a}\\[1pt]\includegraphics[width=0.9\textwidth]{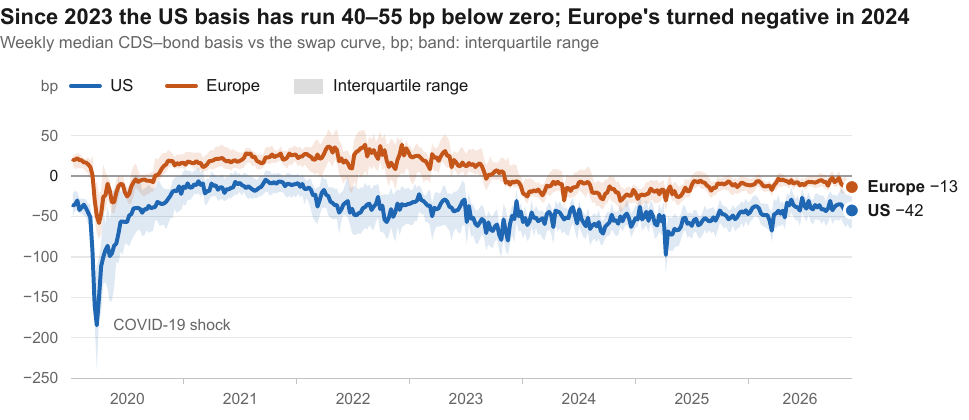}\\[6pt]
\panel{b}\\[1pt]\includegraphics[width=0.9\textwidth]{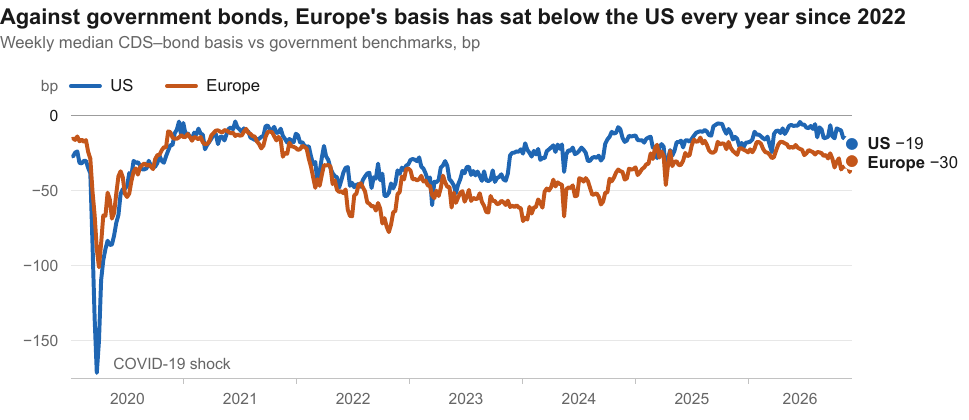}
\caption{Weekly median CDS minus bond basis, bp: (a) against the swap curve via the Z-spread, with shading showing the interquartile range; (b) against government benchmark bonds. Weeks with at least 8 bonds are shown (median: 65 bonds per week in the US, 44 in Europe).}\label{fig:basis}
\end{figure}

\tblguard{16\baselineskip}
\section{4. Results}

\subsection{4.1 Level and sign of the basis: the result is determined by convention}

\tblguard{12\baselineskip}
\textbf{Table 4.} Median basis by year, bp.

{\def\LTcaptype{none} 
\begin{longtable}[]{@{}
  >{\raggedright\arraybackslash}p{(\linewidth - 8\tabcolsep) * \real{0.2000}}
  >{\raggedright\arraybackslash}p{(\linewidth - 8\tabcolsep) * \real{0.2000}}
  >{\raggedright\arraybackslash}p{(\linewidth - 8\tabcolsep) * \real{0.2000}}
  >{\raggedright\arraybackslash}p{(\linewidth - 8\tabcolsep) * \real{0.2000}}
  >{\raggedright\arraybackslash}p{(\linewidth - 8\tabcolsep) * \real{0.2000}}@{}}
\toprule\noalign{}
\begin{minipage}[b]{\linewidth}\raggedright
Year
\end{minipage} & \begin{minipage}[b]{\linewidth}\raggedright
US, vs. swaps
\end{minipage} & \begin{minipage}[b]{\linewidth}\raggedright
US, vs. government bonds
\end{minipage} & \begin{minipage}[b]{\linewidth}\raggedright
Europe, vs. swaps
\end{minipage} & \begin{minipage}[b]{\linewidth}\raggedright
Europe, vs. government bonds
\end{minipage} \\
\midrule\noalign{}
\endhead
\bottomrule\noalign{}
\endlastfoot
2021 & −11.3 & −12.5 & +21.4 & −15.3 \\
2022 & −33.2 & −36.4 & +25.6 & −48.7 \\
2023 & −47.3 & −37.3 & +12.2 & −54.1 \\
2024 & −54.6 & −22.3 & −17.3 & −48.9 \\
2025 & −53.3 & −15.9 & −13.7 & −24.4 \\
2026 & −40.8 & −11.5 & −8.6 & −24.8 \\
\end{longtable}
}

\tblguard{5\baselineskip}
Three observations.

\begin{enumerate}
\def\labelenumi{\arabic{enumi}.}
\tightlist
\item
  \textbf{The basis is systematically different from zero} in both regions and under both conventions. Against the government curve it is negative in every year: the bond pays more than protection on the same risk costs.
\item
  \textbf{The sign depends on the benchmark.} In Europe the basis to the swap curve was positive in 2021--2023 and turned negative in 2024; against government bonds it is negative throughout. The gap between the two measures is the spread between the swap curve and the government curve, a quantity unrelated to the issuer's credit risk.
\item
  \textbf{The cross-regional difference is not robust to the convention.} Against swaps the US looks ``more negative'' (−44 versus −3 bp); against government bonds it is the reverse (−22 versus −31 bp).
\end{enumerate}

\textbf{Methodological implication.} A statement of the form ``the basis is positive/negative'' without naming the benchmark curve is not meaningful. For the Russian market this means that the benchmark (OFZ-PD government bonds or the RUONIA interest-rate swap curve) must be preregistered \emph{before} the first CDS trades; otherwise the sign of the basis becomes a researcher degree of freedom.

\begin{figure}[tbp]
\centering
\begin{minipage}[t]{0.49\textwidth}\centering\panel{a}\\[1pt]\includegraphics[width=\linewidth]{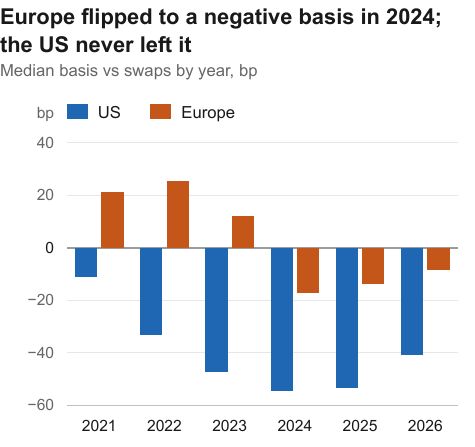}\end{minipage}\hfill
\begin{minipage}[t]{0.49\textwidth}\centering\panel{b}\\[1pt]\includegraphics[width=\linewidth]{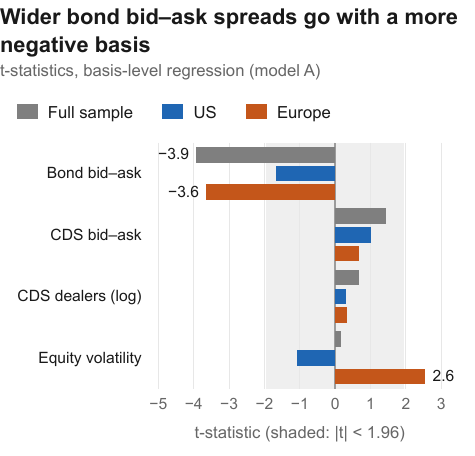}\end{minipage}
\caption{(a) Median basis to swaps by year (bond-weeks). (b) Strength of evidence for Model~A: t-statistics of the coefficients in the regression of the basis level (bond and week FE, clustered by issuer and week); the grey band is $|t|<1.96$.}\label{fig:years_t}
\end{figure}

\tblguard{13\baselineskip}
\subsection{4.2 Determinants of the basis (Model A)}

\tblguard{10\baselineskip}
\textbf{Table 5.} Main specification, full sample. N = 31,187 bond-weeks, 186 bonds, 50 issuers, 359 weeks.

{\def\LTcaptype{none} 
\begin{longtable}[]{@{}lll@{}}
\toprule\noalign{}
Variable & Basis: coef. (t) & \textbar Basis\textbar: coef. (t) \\
\midrule\noalign{}
\endhead
\bottomrule\noalign{}
\endlastfoot
Bond bid--ask, bp & \textbf{−0.776 (−3.93)} & 0.017 (0.08) \\
CDS bid--ask, bp & 1.029 (1.44) & 0.873 (1.70) \\
ln(number of CDS contributors) & 1.007 (0.68) & \textbf{−2.842 (−1.97)} \\
Equity volatility (60-day, annualized) & 1.569 (0.16) & \textbf{22.053 (3.27)} \\
Within R² & 0.027 & 0.078 \\
\end{longtable}
}

By region (\textbar Basis\textbar): bond bid--ask in Europe \textbf{+0.570 (t = 4.04)}, in the US −0.685 (t = −1.13).

\tblguard{13\baselineskip}
\textbf{Table 6.} Robustness (Basis, 2021--2026).

{\def\LTcaptype{none} 
\begin{longtable}[]{@{}
  >{\raggedright\arraybackslash}p{(\linewidth - 6\tabcolsep) * \real{0.2500}}
  >{\raggedright\arraybackslash}p{(\linewidth - 6\tabcolsep) * \real{0.2500}}
  >{\raggedright\arraybackslash}p{(\linewidth - 6\tabcolsep) * \real{0.2500}}
  >{\raggedright\arraybackslash}p{(\linewidth - 6\tabcolsep) * \real{0.2500}}@{}}
\toprule\noalign{}
\begin{minipage}[b]{\linewidth}\raggedright
Specification
\end{minipage} & \begin{minipage}[b]{\linewidth}\raggedright
Bond bid--ask
\end{minipage} & \begin{minipage}[b]{\linewidth}\raggedright
CDS bid--ask
\end{minipage} & \begin{minipage}[b]{\linewidth}\raggedright
N
\end{minipage} \\
\midrule\noalign{}
\endhead
\bottomrule\noalign{}
\endlastfoot
Main (Z to swaps, vendor-interpolated CDS) & −0.724 (−3.76) & 1.386 (1.78) & 29,083 \\
Benchmark: government bonds & −0.650 (−3.89) & 0.990 (1.26) & 29,083 \\
``Clean'': 5Y CDS against 4--6-year bonds & −0.134 (−0.56) & \textbf{1.817 (3.95)} & 8,943 \\
\end{longtable}
}

Interpretation. The signs are consistent with a decomposition of the basis into premia: if the bond spread contains a bond illiquidity premium \(\lambda^{bond}\) and the CDS spread a CDS illiquidity premium \(\lambda^{cds}\), the common default-risk component cancels in the difference, \(\lambda^{bond}\) enters the basis with a minus sign and \(\lambda^{cds}\) with a plus sign. However, which leg turns out to be significant depends on how the basis is constructed: with vendor interpolation of CDS, bond liquidity dominates, whereas in the ``clean'' specification CDS liquidity does. A plausible explanation is that interpolation smooths out the liquidity component of CDS; moreover, the ``clean'' specification has three times fewer observations. The decomposition of this gap and the bootstrap check are in §4.7. We regard only the qualitative result as robust: the liquidity of both legs enters the basis with the theoretically expected signs. Hypothesis H4 (bond illiquidity increases \textbar basis\textbar) is confirmed in Europe and not confirmed in the US. CDS dealer depth reduces \textbar basis\textbar{} (p = 0.049), which is consistent with interpreting the basis as a consequence of limits to arbitrage (Bai \& Collin-Dufresne, 2019).

\tblguard{12\baselineskip}
\subsection{4.3 Co-movement (Model B)}

\tblguard{9\baselineskip}
\textbf{Table 7.} Regression of weekly changes in the 5Y CDS on changes in the 5Y Z-spread.

{\def\LTcaptype{none} 
\begin{longtable}[]{@{}
  >{\raggedright\arraybackslash}p{(\linewidth - 10\tabcolsep) * \real{0.1667}}
  >{\raggedright\arraybackslash}p{(\linewidth - 10\tabcolsep) * \real{0.1667}}
  >{\raggedright\arraybackslash}p{(\linewidth - 10\tabcolsep) * \real{0.1667}}
  >{\raggedright\arraybackslash}p{(\linewidth - 10\tabcolsep) * \real{0.1667}}
  >{\raggedright\arraybackslash}p{(\linewidth - 10\tabcolsep) * \real{0.1667}}
  >{\raggedright\arraybackslash}p{(\linewidth - 10\tabcolsep) * \real{0.1667}}@{}}
\toprule\noalign{}
\begin{minipage}[b]{\linewidth}\raggedright
Sample
\end{minipage} & \begin{minipage}[b]{\linewidth}\raggedright
N
\end{minipage} & \begin{minipage}[b]{\linewidth}\raggedright
Issuers
\end{minipage} & \begin{minipage}[b]{\linewidth}\raggedright
β (s.e.)
\end{minipage} & \begin{minipage}[b]{\linewidth}\raggedright
β with week effects (s.e.)
\end{minipage} & \begin{minipage}[b]{\linewidth}\raggedright
Correlation of changes
\end{minipage} \\
\midrule\noalign{}
\endhead
\bottomrule\noalign{}
\endlastfoot
All & 7,642 & 48 & 0.308 (0.054) & 0.248 (0.047) & 0.475 \\
US & 3,851 & 25 & 0.203 (0.053) & 0.264 (0.069) & 0.399 \\
Europe & 3,791 & 23 & 0.4755 (0.056) & 0.364 (0.033) & 0.577 \\
\end{longtable}
}

H1 is confirmed in sign. The coefficient is substantially below one: this is the effect of measurement error in the bond spread (attenuation bias) anticipated when H1 was formulated. In the cointegration representation (Model C) the median normalized vector is (1, −0.73), which is closer to one than the regression in differences and is consistent with an explanation based on noise in short-horizon changes.

\begin{figure}[tbp]
\centering
\includegraphics[width=0.62\textwidth]{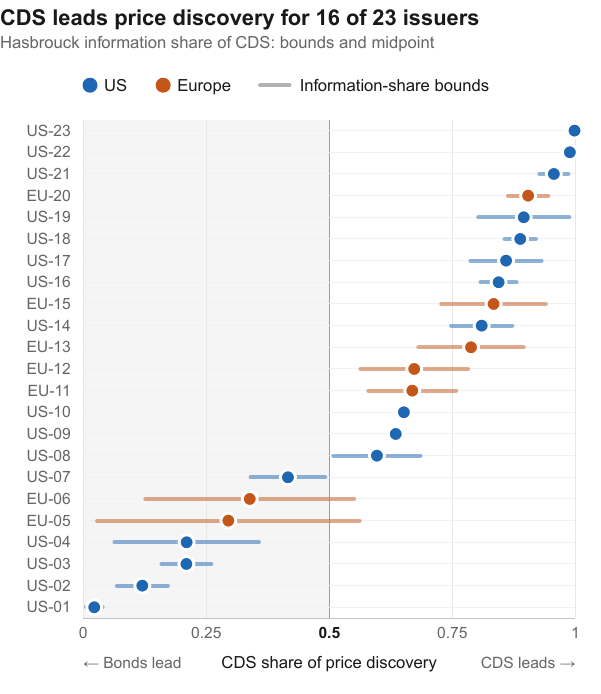}
\caption{CDS share of price discovery by Hasbrouck for the 23 cointegrated issuers: the segment shows the information-share bounds and the dot the midpoint; blue denotes the US, rust Europe; the dashed line is 0.5. Issuers are anonymized.}\label{fig:pd}
\end{figure}

\tblguard{15\baselineskip}
\subsection{4.4 Price discovery (Model C)}

\tblguard{12\baselineskip}
\textbf{Table 8.} Price discovery measures.

{\def\LTcaptype{none} 
\begin{longtable}[]{@{}>{\raggedright\arraybackslash}p{0.31\linewidth}*{4}{>{\centering\arraybackslash}p{0.135\linewidth}}@{}}
\toprule\noalign{}
& Daily: US & Daily: Europe & Daily: all & Weekly: all \\
\midrule\noalign{}
\endhead
\bottomrule\noalign{}
\endlastfoot
Issuers with valid estimates & 16 & 7 & 23 & 13 \\
Median Gonzalo--Granger share (CDS) & 1.047 & 0.851 & 1.028 & 1.057 \\
Median Hasbrouck share (CDS, midpoint) & 0.730 & 0.672 & 0.672 & 0.702 \\
CDS leads (GG \textgreater{} 0.5) & 88 \% & 71 \% & 83 \% & 92 \% \\
CDS leads (Hasbrouck \textgreater{} 0.5) & 69 \% & 71 \% & 70 \% & 77 \% \\
\end{longtable}
}

Of the 39 issuers with \ensuremath{\geq} 400 observations, cointegration is found for 27; for 4 of them the Gonzalo--Granger share is outside the admissible range, leaving 23. In the mature market, CDS leads price discovery: the result of Blanco et al.~(2005) is reproduced for 2021--2026; Zhu (2006) and Norden \& Weber (2009) reach the same conclusion. A GG share above 0.5 means that the bond bears most of the adjustment load, and this is the case for most issuers (Table~8). A share above one says more: when \(\alpha_{bond} - \alpha_{CDS} > 0\), the condition \(GG_{CDS} > 1\) is equivalent to \(\alpha_{CDS} > 0\), that is, the CDS spread does not adjust towards the bond; of the 13 issuers with GG \textgreater{} 1 the condition holds for 7, while for the other 6 the CDS spread takes part in the correction.

\textbf{Limitation.} The bond prices used are evaluated rather than transaction prices; the lag of evaluated prices mechanically biases the result in favor of CDS. Moving to weekly frequency, where a lag of a few days is immaterial, does not change the result; this bias cannot be fully eliminated with the available data.

\begin{figure}[H]
\centering
\begin{minipage}[t]{0.49\textwidth}\centering\panel{a}\\[1pt]\includegraphics[width=\linewidth]{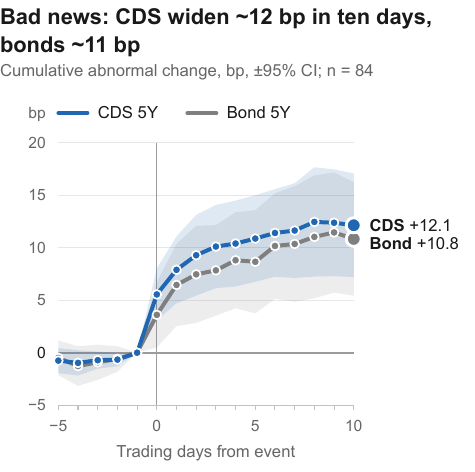}\end{minipage}\hfill
\begin{minipage}[t]{0.49\textwidth}\centering\panel{b}\\[1pt]\includegraphics[width=\linewidth]{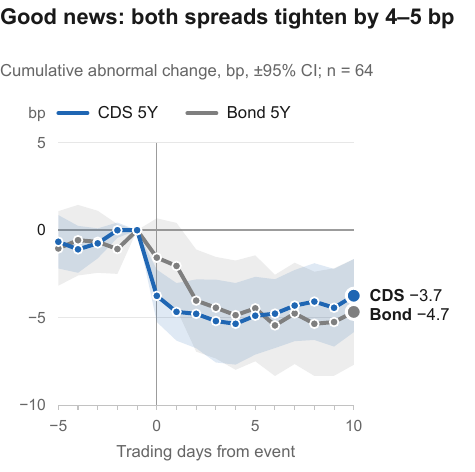}\end{minipage}
\caption{Cumulative abnormal change in 5Y CDS and 5Y bond spreads around idiosyncratic equity moves of 7\,\% or more, bp, ±95\,\% CI: (a) negative news, $n=84$; (b) positive news, $n=64$.}\label{fig:events}
\end{figure}

\clearpage
\tblguard{16\baselineskip}
\subsection{4.5 Response to news (Model D)}

\tblguard{13\baselineskip}
\textbf{Table 9.} Cumulative abnormal spread changes, bp (t-statistics).

{\def\LTcaptype{none} 
\begin{longtable}[]{@{}>{\raggedright\arraybackslash}p{0.31\linewidth}*{4}{>{\centering\arraybackslash}p{0.135\linewidth}}@{}}
\toprule\noalign{}
& Day & CDS 5Y & Bond 5Y & CDS − bond difference \\
\midrule\noalign{}
\endhead
\bottomrule\noalign{}
\endlastfoot
Negative (n = 84) & 0 & 5.55 (4.37) & 3.60 (2.28) & \textbf{1.94 (2.35)} \\
& +1 & 7.89 (4.86) & 6.46 (3.23) & 1.44 (1.30) \\
& +5 & 10.87 (5.17) & 8.66 (3.45) & 2.21 (1.69) \\
& +10 & 12.14 (4.82) & 10.84 (3.93) & 1.30 (0.84) \\
Positive (n = 64) & 0 & −3.75 (−4.91) & −1.57 (−1.37) & −2.18 (−1.83) \\
& +1 & −4.67 (−5.56) & −2.04 (−1.63) & \textbf{−2.63 (−2.21)} \\
& +5 & −4.89 (−4.31) & −4.46 (−2.89) & −0.42 (−0.33) \\
& +10 & −3.74 (−3.52) & −4.67 (−3.03) & 0.93 (0.70) \\
\end{longtable}
}

CDS reacts faster than the bond to both negative and positive news. The CDS-minus-bond difference is significant at the 5 \% level on the day of a negative event (1.94 bp, t = 2.35) and by day +1 after a positive one (−2.63 bp, t = −2.21); on the day of a positive event it is of the same order but insignificant (t = −1.83). By day 5--10 the difference disappears. H3 as originally formulated (``CDS reacts faster to \emph{negative} events, with weaker asymmetry for positive ones'', §3.4) is confirmed as regards speed but not as regards asymmetry: the CDS lead is of similar size in both directions.

\textbf{Correction to the initial version.} In the original calculation each event was matched to the nearest subsequent bond spread observation with no limit on its distance (375 events). This mixed the reaction with subsequent days and gave a different conclusion (an identical reaction to negative news). The version reported here requires an observation within 3 days of the event; the number of events fell to 148, but the reaction window is defined correctly.

\begin{figure}[H]
\centering
\includegraphics[width=\textwidth]{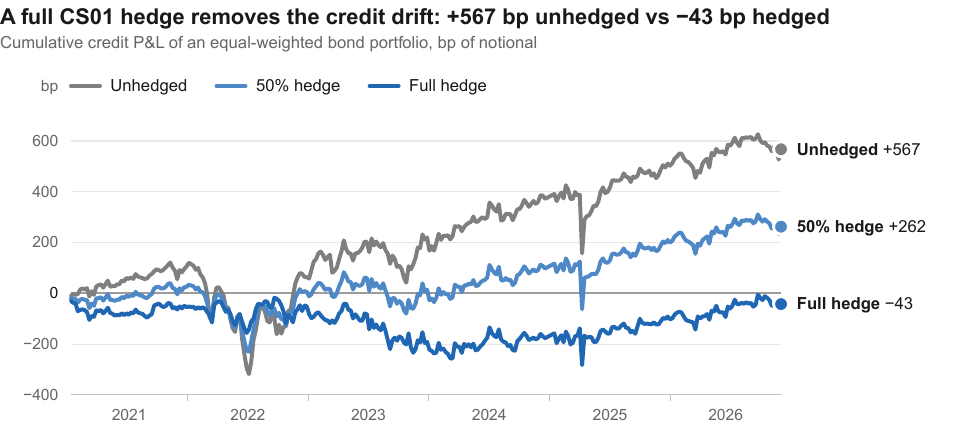}
\caption{Cumulative credit P\&L of the equal-weighted bond portfolio, bp of notional: unhedged, with a 50\,\% CS01 hedge, and with a full CS01 hedge (305 weeks, 48 issuers; interest-rate risk is assumed hedged; margin of 2\,\% and funding of 4\,\% are assumptions).}\label{fig:hedge}
\end{figure}

\tblguard{19\baselineskip}
\subsection{4.6 Hedging effectiveness (Model E)}

\tblguard{16\baselineskip}
\textbf{Table 10.} Credit P\&L of the portfolio, 305 weeks, 48 issuers, 7,640 issuer-weeks (bp of notional).

{\def\LTcaptype{none} 
\begin{longtable}[]{@{}
  >{\raggedright\arraybackslash}p{(\linewidth - 14\tabcolsep) * \real{0.1250}}
  >{\raggedright\arraybackslash}p{(\linewidth - 14\tabcolsep) * \real{0.1250}}
  >{\raggedright\arraybackslash}p{(\linewidth - 14\tabcolsep) * \real{0.1250}}
  >{\raggedright\arraybackslash}p{(\linewidth - 14\tabcolsep) * \real{0.1250}}
  >{\raggedright\arraybackslash}p{(\linewidth - 14\tabcolsep) * \real{0.1250}}
  >{\raggedright\arraybackslash}p{(\linewidth - 14\tabcolsep) * \real{0.1250}}
  >{\raggedright\arraybackslash}p{(\linewidth - 14\tabcolsep) * \real{0.1250}}
  >{\raggedright\arraybackslash}p{(\linewidth - 14\tabcolsep) * \real{0.1250}}@{}}
\toprule\noalign{}
\begin{minipage}[b]{\linewidth}\raggedright
Strategy
\end{minipage} & \begin{minipage}[b]{\linewidth}\raggedright
Return, p.a.
\end{minipage} & \begin{minipage}[b]{\linewidth}\raggedright
Volatility, p.a.
\end{minipage} & \begin{minipage}[b]{\linewidth}\raggedright
VaR95 (weekly)
\end{minipage} & \begin{minipage}[b]{\linewidth}\raggedright
ES95 (weekly)
\end{minipage} & \begin{minipage}[b]{\linewidth}\raggedright
Max. drawdown
\end{minipage} & \begin{minipage}[b]{\linewidth}\raggedright
Variance reduction
\end{minipage} & \begin{minipage}[b]{\linewidth}\raggedright
ES reduction
\end{minipage} \\
\midrule\noalign{}
\endhead
\bottomrule\noalign{}
\endlastfoot
Unhedged & 96.8 & 212.2 & 35.1 & 67.4 & 439.5 & --- & --- \\
CS01 25 \%, weekly & 70.7 & 190.5 & 34.1 & 58.4 & 355.2 & 19.5 \% & 13.4 \% \\
CS01 50 \%, weekly & 44.7 & 173.2 & 32.2 & 49.9 & 270.8 & 33.4 \% & 26.0 \% \\
CS01 100 \%, weekly & −7.3 & 157.9 & 30.4 & 45.2 & 266.1 & 44.7 \% & 33.0 \% \\
CS01 100 \%, monthly & −1.5 & 158.0 & 30.3 & 45.1 & 251.1 & 44.6 \% & 33.1 \% \\
\end{longtable}
}

\textbf{Decomposition of the full hedge} (bp per year): bond carry +90.6; CDS premium −75.8; bond mark-to-market +6.1; CDS mark-to-market +0.6; transaction costs −20.9 (46 \% of which arises when issuers enter the portfolio); margin funding −7.9; total −7.3. The total is +17.1 in the US and −18.7 in Europe.

\tblguard{5\baselineskip}
Interpretation.

\begin{enumerate}
\def\labelenumi{\arabic{enumi}.}
\tightlist
\item
  \textbf{The hedge works as insurance against tails}: drawdown falls by 40 \% and ES95 by a third.
\item
  \textbf{The variance reduction is limited (45 \%)}, a consequence of incomplete co-movement (β = 0.31, §4.3). Part of this ``incompleteness'' is noise in the evaluated bond prices, so the actual effectiveness of the hedge may be somewhat higher than measured.
\item
  \textbf{The hedged position earns approximately the negative of the basis, net of costs}, as the absence of arbitrage implies. The positive carry of the full hedge (+15 bp = 90.6 − 75.8) is the negative basis; it is almost entirely consumed by costs and margin funding. In the US, where the basis is more negative, the hedge remains profitable; in Europe it does not.
\item
  \textbf{A partial hedge is a sensible compromise}: a 50 \% CS01 hedge preserves 45 bp of annual return while reducing ES by 26 \% and drawdown by 38 \%.
\item
  Monthly rebalancing gives practically the same risk as weekly rebalancing (variance reduction of 44.6 \% versus 44.7 \%) and costs less: the return is −1.5 versus −7.3 bp per year.
\end{enumerate}

\textbf{The full CS01 hedge is practically variance-optimal.} Let \(x\) be the weekly P\&L of the unhedged portfolio and \(y\) the P\&L of the full CS01 hedge; a position with hedge fraction \(k\) then has variance \(\mathrm{Var}(x + k y)\). No fraction \(k\) reduces the variance by more than \(\rho^2\), where \(\rho\) is the correlation between \(x\) and \(y\); the bound is attained at \(k^* = -\mathrm{Cov}(x, y)/\mathrm{Var}(y)\). On the weekly portfolio returns \(\rho^2 = 0.4467\) and \(k^* = 1.004\): the full hedge (\(k = 1\)) sits almost exactly at the variance minimum and reduces the variance by 44.67 \%, that is, by \(\rho^2\) up to rounding. Changing the size of the hedge cannot reduce the variance noticeably; the remaining 55 \% of the variance is mostly basis risk. With \(h = D/\text{RPV01}\) the hedged P\&L equals \(r^{bond} + h\,r^{cds} = (Z_{t-1} - h\,\text{CDS}_{t-1})/52 + D\,(\Delta\text{CDS}_t - \Delta Z_t)\), so its fluctuations are essentially driven by the term \(D\,\Delta\text{Basis}_t\) (costs and margin change little from week to week).

H6 is confirmed as originally formulated (§3.4): the reduction in tail risk is real, but the full hedge does not pay for itself out of the credit spread income.

\subsection{4.7 Robustness of Model A}

\begin{figure}[tbp]
\centering
\includegraphics[width=\textwidth]{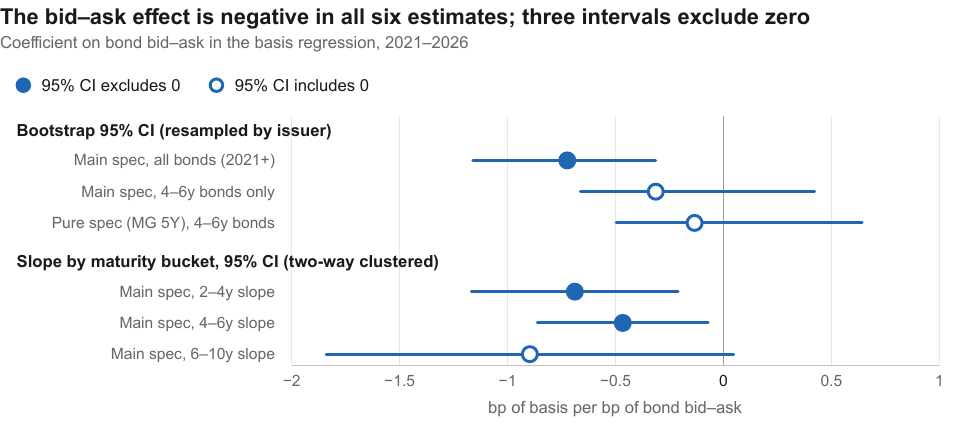}
\caption{Coefficient on bond bid--ask in the basis regression (2021--2026, bond and week FE). The top three rows show 95\,\% bootstrap intervals by issuer (299 replications); the bottom three show slopes by maturity bucket in the full sample, with 95\,\% CIs from two-way clustered standard errors.}\label{fig:robust}
\end{figure}

Table 6 left open the question of why the coefficient on bond bid--ask falls from −0.72 to −0.13 in the ``clean'' specification: because of the change in the basis measure or because of the change in the sample? We separated these two effects and checked the robustness of the main estimate to the choice of issuers. The calculations use the same data as the main estimates.

\tblguard{15\baselineskip}
\textbf{Table 11.} Coefficient on bond bid--ask (Basis, 2021--2026, bond and week FE).

{\def\LTcaptype{none} 
\begin{longtable}[]{@{}
  >{\raggedright\arraybackslash}p{(\linewidth - 10\tabcolsep) * \real{0.1667}}
  >{\raggedright\arraybackslash}p{(\linewidth - 10\tabcolsep) * \real{0.1667}}
  >{\raggedright\arraybackslash}p{(\linewidth - 10\tabcolsep) * \real{0.1667}}
  >{\raggedright\arraybackslash}p{(\linewidth - 10\tabcolsep) * \real{0.1667}}
  >{\raggedright\arraybackslash}p{(\linewidth - 10\tabcolsep) * \real{0.1667}}
  >{\raggedright\arraybackslash}p{(\linewidth - 10\tabcolsep) * \real{0.1667}}@{}}
\toprule\noalign{}
\begin{minipage}[b]{\linewidth}\raggedright
Specification
\end{minipage} & \begin{minipage}[b]{\linewidth}\raggedright
Coef.
\end{minipage} & \begin{minipage}[b]{\linewidth}\raggedright
t (issuer × week clusters)
\end{minipage} & \begin{minipage}[b]{\linewidth}\raggedright
Bootstrap by issuer, 95 \% CI
\end{minipage} & \begin{minipage}[b]{\linewidth}\raggedright
Share of negative estimates
\end{minipage} & \begin{minipage}[b]{\linewidth}\raggedright
N
\end{minipage} \\
\midrule\noalign{}
\endhead
\bottomrule\noalign{}
\endlastfoot
Main, all bonds & −0.724 & −3.76 & {[}−1.161, −0.314{]} & 100 \% & 29,083 \\
Main, 4--6-year bonds only & −0.314 & −1.44 & {[}−0.663, 0.422{]} & 87 \% & 8,943 \\
``Clean'', 4--6-year bonds & −0.134 & −0.56 & {[}−0.497, 0.642{]} & 69 \% & 8,943 \\
\end{longtable}
}

The bootstrap uses 299 replications, resampling whole issuers. When issuers are dropped one at a time (leave-one-issuer-out), the main estimate stays within {[}−0.781, −0.601{]}: no single issuer determines it.

\tblguard{10\baselineskip}
About 70 \% of the gap (−0.72 → −0.31) is explained by the change of subsample, and the remainder (−0.31 → −0.13) by the change of basis measure. Moreover, the effect is not concentrated in issues with distant maturities. In the full sample with slopes by maturity bucket it is negative everywhere and comparable in size (Table~12).

\textbf{Table 12.} Coefficient on bond bid--ask by maturity bucket (full sample).

{\def\LTcaptype{none} 
\begin{longtable}[]{@{}lll@{}}
\toprule\noalign{}
Maturity & Slope & t \\
\midrule\noalign{}
\endhead
\bottomrule\noalign{}
\endlastfoot
2--4 years & −0.689 & −2.82 \\
4--6 years & −0.466 & −2.31 \\
6--10 years & −0.897 & −1.86 \\
\end{longtable}
}

Hence the ``disappearance'' of the effect in the ``clean'' specification mostly reflects a loss of power: three times fewer observations, and the week effects are estimated from fewer bonds. This is not a refutation of the mechanism. The conclusion of §4.2 is refined: the negative effect of bond illiquidity on the basis is robust to the choice of issuers and keeps its sign in all maturity buckets, although in the 6--10-year bucket it is significant only at the 10 \% level (t = −1.86). CDS liquidity is significant only in the 4--6-year subsample, in both specifications (+1.55 and +1.82).

\subsection{4.8 Financial sector}

The main sample excluded financial companies (§2.2). We ran the same pipeline on 30 pre-selected financial issuers (15 US, 15 Europe) with the same bond selection rule: senior unsecured, fixed coupon, contract currency.

\textbf{Attrition.} Bonds passing the selection exist for 12 of the 15 US issuers and for only 7 of the 15 European ones. Dropped were Aegon, BBVA, Santander, Barclays, Commerzbank, Deutsche Bank, NatWest and Standard Chartered, and in the US Citigroup, JPMorgan and Apollo Debt Solutions BDC. For these issuers the selection step found no eligible issue at all. A probable reason is the structure of bank debt (fix-to-float, senior non-preferred, issuance through a holding company), but we did not test it separately. We did not change the selection rule after inspecting the data, so the results for European banks refer to an unrepresentative subsample.

\tblguard{20\baselineskip}
\textbf{Table 13.} Financial and non-financial issuers.

{\def\LTcaptype{none} 
\begin{longtable}[]{@{}
  >{\raggedright\arraybackslash}p{(\linewidth - 4\tabcolsep) * \real{0.3333}}
  >{\raggedright\arraybackslash}p{(\linewidth - 4\tabcolsep) * \real{0.3333}}
  >{\raggedright\arraybackslash}p{(\linewidth - 4\tabcolsep) * \real{0.3333}}@{}}
\toprule\noalign{}
\begin{minipage}[b]{\linewidth}\raggedright
Measure
\end{minipage} & \begin{minipage}[b]{\linewidth}\raggedright
Non-financial
\end{minipage} & \begin{minipage}[b]{\linewidth}\raggedright
Financial
\end{minipage} \\
\midrule\noalign{}
\endhead
\bottomrule\noalign{}
\endlastfoot
Issuers / bonds in Model A & 50 / 186 & 18 / 52 \\
Median basis vs. swaps, US & −44.2 & −38.8 \\
Median basis vs. swaps, Europe & −2.9 & −19.3 \\
Median basis vs. government bonds, Europe & −31.3 & −48.4 \\
Model A: bond bid--ask → basis & −0.776 (t −3.93) & −0.23 (t −1.90) \\
Model A, Europe: bond bid--ask → \textbar basis\textbar{} & +0.570 (t 4.04) & +0.29 (t 7.31) \\
Model B: β (issuer FE) & 0.31 & 0.17 \\
Model B: β (issuer and week FE) & 0.25 & 0.04 \\
Price discovery: GG / Hasbrouck (median) & 1.03 / 0.67 & 0.99 / 0.68 (8 issuers) \\
Full CS01 hedge: reduction in variance / ES95 / drawdown & 45 \% / 33 \% / 40 \% & 34 \% / 20 \% / 22 \% \\
\end{longtable}
}

Three conclusions.

\begin{enumerate}
\def\labelenumi{\arabic{enumi}.}
\tightlist
\item
  \textbf{The basis of European financial issuers is markedly more negative}, especially after 2022: −20.9 bp in 2023 and −32.8 bp in 2024 versus +8.8 bp in 2021.
\item
  \textbf{The co-movement of bank CDS and bonds is almost entirely systematic.} After accounting for week effects, β falls from 0.17 to 0.04. The issuer-specific link between the legs is weak, so a CS01 hedge of an individual bank reduces risk less effectively (variance −34 \% versus −45 \%).
\item
  \textbf{CDS leadership in price discovery and the effect of bond liquidity on \textbar basis\textbar{} in Europe are reproduced.} The signs are the same, but price discovery is estimated for only 8 cointegrated issuers.
\end{enumerate}

\subsection{4.9 Russia: the offshore CDS market in 2010--2022 and sanctions (H8)}

\textbf{Data.} The raw data contain CDS on 14 Russian issuers. A check showed that the quote source determines whether a series can be considered a market series:

\begin{itemize}
\tightlist
\item
  \textbf{Dealer composites (\texttt{=MG}, \texttt{=RR})} respond to events. These are the sovereign (2010--2022), Gazprom (2009--2023, with a gap from 11 Feb to 21 Mar 2022), LUKOIL (2019--2022), VEB.RF (2015--2019) and VTB (2012--2018, sparse).
\item
  \textbf{The \texttt{=FN} series} (Rosneft, Gazprom Neft, Gazprombank, Russian Agricultural Bank (Rosselkhozbank), Russian Railways (RZD)) do not respond to any event. On 24 Feb 2022 the sovereign CDS rose 9.1-fold within 10 days while these series did not change; in April 2018 the Rosselkhozbank ``CDS'' fell by 59 bp when the sovereign rose. We treat them as model-generated curves and exclude them from the analysis.
\item
  \textbf{ALROSA (\texttt{=R})} is excluded by a formal rule: the series changes on fewer than 80 \% of days in the event window (44--67 \%).
\end{itemize}

We report no results for the remaining three issuers.

The analysis window is 2010 to 31 Mar 2022. We originally planned to end it on 4 Mar 2022 and extended it to 31 Mar 2022 so that the [0, +10] window of the 24 Feb 2022 event is complete.

\textbf{Event study.} We use cumulative changes in the 5-year CDS net of the European CDS factor (the median daily change across the European issuers of the main sample; in 2014 quotes are available for 31 of 40), without filling gaps.

\begin{figure}[tbp]
\centering
\begin{minipage}[t]{0.66\textwidth}\centering\panel{a}\\[1pt]\includegraphics[width=\linewidth]{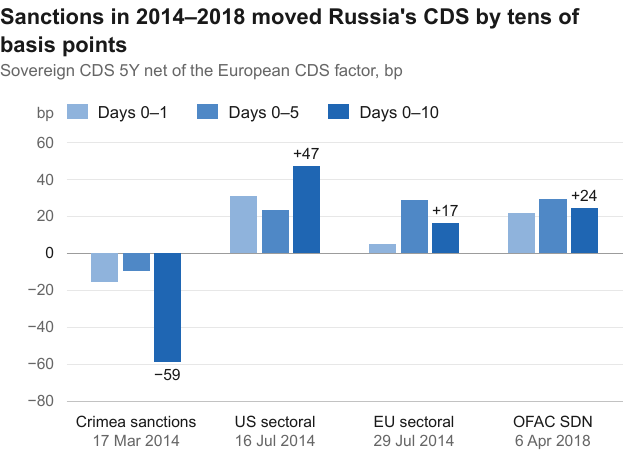}\end{minipage}\hfill
\begin{minipage}[t]{0.31\textwidth}\centering\panel{b}\\[1pt]\includegraphics[width=\linewidth]{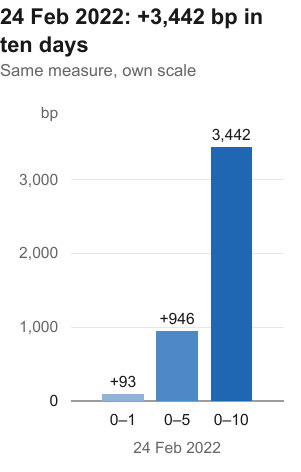}\end{minipage}
\caption{Cumulative change in the Russian sovereign 5Y CDS (\texttt{=MG}) net of the European CDS factor, bp, over horizons of [0,+1], [0,+5] and [0,+10] trading days: (a) sanctions events of 2014--2018; (b) 24 Feb 2022 (separate scale).}\label{fig:ru_events}
\end{figure}

\tblguard{15\baselineskip}
\textbf{Table 14.} Response of the Russian sovereign CDS (\texttt{=MG}), bp.

{\def\LTcaptype{none} 
\begin{longtable}[]{@{}
  >{\raggedright\arraybackslash}p{(\linewidth - 10\tabcolsep) * \real{0.3000}}
  >{\raggedright\arraybackslash}p{(\linewidth - 10\tabcolsep) * \real{0.1300}}
  >{\raggedright\arraybackslash}p{(\linewidth - 10\tabcolsep) * \real{0.1100}}
  >{\raggedright\arraybackslash}p{(\linewidth - 10\tabcolsep) * \real{0.1100}}
  >{\raggedright\arraybackslash}p{(\linewidth - 10\tabcolsep) * \real{0.1200}}
  >{\raggedright\arraybackslash}p{(\linewidth - 10\tabcolsep) * \real{0.2300}}@{}}
\toprule\noalign{}
\begin{minipage}[b]{\linewidth}\raggedright
Event
\end{minipage} & \begin{minipage}[b]{\linewidth}\raggedright
Level on the previous day
\end{minipage} & \begin{minipage}[b]{\linewidth}\raggedright
{[}0, +1{]}
\end{minipage} & \begin{minipage}[b]{\linewidth}\raggedright
{[}0, +5{]}
\end{minipage} & \begin{minipage}[b]{\linewidth}\raggedright
{[}0, +10{]}
\end{minipage} & \begin{minipage}[b]{\linewidth}\raggedright
Level ratio (+10 / −1)
\end{minipage} \\
\midrule\noalign{}
\endhead
\bottomrule\noalign{}
\endlastfoot
17 Mar 2014: first US/EU sanctions (Crimea) & 277.8 & −15.3 & −9.6 & \textbf{−58.9} & 0.8 \\
16 Jul 2014: US sectoral sanctions (SSI) & 183.8 & +31.3 & +23.5 & \textbf{+47.3} & 1.3 \\
29 Jul 2014: EU sectoral sanctions & 225.8 & +4.8 & +29.0 & +16.5 & 1.1 \\
6 Apr 2018: OFAC SDN list & 117.5 & +22.1 & +29.7 & +24.4 & 1.2 \\
24 Feb 2022: start of military action, sanctions package & 428.8 & +92.8 & +945.7 & \textbf{+3,441.6} & 9.1 \\
\end{longtable}
}

The Gazprom CDS changed by −65.6 bp over 10 days from 17 Mar 2014, that is, in the same direction as the sovereign. The fall in spreads after the first sanctions is consistent with the main widening having occurred before the event: from 28 Feb to 14 Mar 2014 the sovereign CDS rose from 191.2 to 277.8 bp (+87 bp), and the sanctions themselves turned out milder than expected. The subsequent sanctions (July 2014 and April 2018) widened the sovereign CDS by 16--47 bp over 10 days; only 2022 was a regime change. Each event is represented by one or two series, so statistical inference by events is impossible; this is a descriptive chronology.

\begin{figure}[tbp]
\centering
\includegraphics[width=\textwidth]{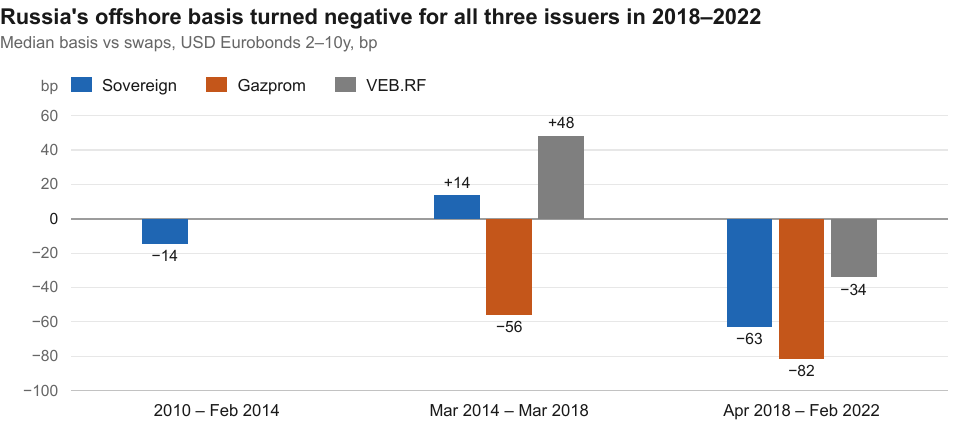}
\caption{Median offshore basis (5Y CDS minus the Z-spread to swaps of USD Eurobonds with 2--10 years to maturity), bp, by period. Periods with fewer than 50 bond-days are not shown. Raw medians mix the change in the basis with changes in the composition of bonds; estimates with bond FE are given in the text.}\label{fig:ru_basis}
\end{figure}

\tblguard{15\baselineskip}
\textbf{Offshore basis.} The basis is computed as the 5Y CDS (\texttt{=MG}) minus the Z-spread to swaps of USD Eurobonds with remaining maturity of 2--10 years.

\textbf{Table 15.} Median offshore basis by period, bp.

{\def\LTcaptype{none} 
\begin{longtable}[]{@{}
  >{\raggedright\arraybackslash}p{(\linewidth - 8\tabcolsep) * \real{0.2000}}
  >{\raggedright\arraybackslash}p{(\linewidth - 8\tabcolsep) * \real{0.2000}}
  >{\raggedright\arraybackslash}p{(\linewidth - 8\tabcolsep) * \real{0.2000}}
  >{\raggedright\arraybackslash}p{(\linewidth - 8\tabcolsep) * \real{0.2000}}
  >{\raggedright\arraybackslash}p{(\linewidth - 8\tabcolsep) * \real{0.2000}}@{}}
\toprule\noalign{}
\begin{minipage}[b]{\linewidth}\raggedright
Issuer
\end{minipage} & \begin{minipage}[b]{\linewidth}\raggedright
2010 -- Feb 2014
\end{minipage} & \begin{minipage}[b]{\linewidth}\raggedright
Mar 2014 -- Mar 2018
\end{minipage} & \begin{minipage}[b]{\linewidth}\raggedright
Apr 2018 -- Feb 2022
\end{minipage} & \begin{minipage}[b]{\linewidth}\raggedright
24 Feb -- 31 Mar 2022
\end{minipage} \\
\midrule\noalign{}
\endhead
\bottomrule\noalign{}
\endlastfoot
Sovereign & −14.5 (114 days, 1 bond) & +13.8 (1,033 days, 1 bond) & −62.9 (4,406 days, 6 bonds) & −324.7 (18 days) \\
Gazprom & --- & −56.0 (168 days) & −81.5 (1,539 days) & (2 days) \\
VEB.RF & --- & +48.4 (184 days) & −34.0 (281 days) & --- \\
\end{longtable}
}

\tblguard{12\baselineskip}
Raw medians mix the change in the basis with changes in the composition of bonds. We therefore estimated the shift after 6 Apr 2018 with bond fixed effects on weekly data (HAC, 8 lags; Table~16).

\textbf{Table 16.} Shift of the offshore basis after 6 Apr 2018, estimates with bond fixed effects.

{\def\LTcaptype{none} 
\begin{longtable}[]{@{}llll@{}}
\toprule\noalign{}
Issuer & Shift, bp (t) & Controlling for CDS level (t) & Bond-weeks \\
\midrule\noalign{}
\endhead
\bottomrule\noalign{}
\endlastfoot
Gazprom & \textbf{−27.7 (−4.48)} & \textbf{−25.5 (−3.57)} & 346 \\
VEB.RF & \textbf{−90.4 (−4.40)} & \textbf{−103.7 (−5.46)} & 97 \\
Sovereign & −9.0 (−1.90) & +4.8 (0.81) & 1,140 \\
\end{longtable}
}

\textbf{Interpretation (H8).} After the 2018 sanctions the Eurobonds of quasi-sovereign issuers (Gazprom, VEB.RF) cheapened relative to CDS by 28--90 bp. This is consistent with segmentation: sanctions restrictions narrowed the circle of bondholders more than the circle of protection sellers. The sovereign shows no robust shift: the apparent change in the median is explained by the composition of issues and the CDS level. We therefore test H8 in a weakened form, as segmentation between offshore bonds and CDS under sanctions. The original formulation (onshore versus offshore) cannot be tested on these data: ruble CDS did not exist before the launch on the Moscow Exchange.

\tblguard{12\baselineskip}
\section{5. Summary of the hypotheses}

\textbf{Table 17.} Hypotheses H1--H8 (§3.4): predictions and results of the tests in mature markets.

{\def\LTcaptype{none} 
\begin{longtable}[]{@{}
  >{\raggedright\arraybackslash}p{(\linewidth - 6\tabcolsep) * \real{0.2500}}
  >{\raggedright\arraybackslash}p{(\linewidth - 6\tabcolsep) * \real{0.2500}}
  >{\raggedright\arraybackslash}p{(\linewidth - 6\tabcolsep) * \real{0.2500}}
  >{\raggedright\arraybackslash}p{(\linewidth - 6\tabcolsep) * \real{0.2500}}@{}}
\toprule\noalign{}
\begin{minipage}[b]{\linewidth}\raggedright
Hypothesis
\end{minipage} & \begin{minipage}[b]{\linewidth}\raggedright
Prediction
\end{minipage} & \begin{minipage}[b]{\linewidth}\raggedright
Result in mature markets
\end{minipage} & \begin{minipage}[b]{\linewidth}\raggedright
Status
\end{minipage} \\
\midrule\noalign{}
\endhead
\bottomrule\noalign{}
\endlastfoot
H1 & CDS and the bond spread are positively related, vector \ensuremath{\approx} (1, −1) & β = 0.31 (differences), vector (1, −0.73) & Confirmed in sign; coefficient \textless{} 1 because of measurement error \\
H2 & Basis \ensuremath{\neq} 0; positive in the early period of the Russian market & Basis \ensuremath{\neq} 0; negative to government bonds; to swaps the sign depends on the region and period & \ensuremath{\neq} 0 confirmed. The positive sign is a forecast for the \emph{Russian} market; it is not tested here, but the mature market gives the opposite benchmark \\
H3 & CDS reacts faster to negative events & CDS is faster for both negative and positive events & Speed: yes; asymmetry: not confirmed \\
H4 & Bond illiquidity increases \textbar basis\textbar{} & Europe: +0.57 (t = 4.0), for financials +0.29 (t = 7.3); US: insignificant & Partially confirmed (Europe) \\
H5 & An increase in initial margin raises CDS and the basis & No data on margin for individual CDS & Not tested \\
H6 & CDS reduces tail risk, the full hedge does not pay for itself & ES −33 \%, drawdown −40 \%, return +97 → −7 bp & Confirmed \\
H7 & Bonds lead in the early Russian market & CDS leads in the mature market (70--83 \% of issuers) & Mature benchmark obtained; the Russian prediction is the opposite, to be tested after launch \\
H8 & Onshore/offshore segmentation & Russia's offshore market 2010--2022: after 2018 the basis of quasi-sovereigns shifted by −28 (Gazprom) and −90 bp (VEB.RF); no shift for the sovereign & Tested in a weakened form (offshore bonds vs. CDS under sanctions): partially confirmed; onshore/offshore cannot be tested until ruble CDS are launched \\
\end{longtable}
}

\section{6. Implications for the Russian CDS market}

\tblguard{5\baselineskip}
\textbf{Transferable: methodology.}

\begin{enumerate}
\def\labelenumi{\arabic{enumi}.}
\tightlist
\item
  \textbf{The benchmark curve for the basis must be fixed in advance.} In mature markets the choice between the swap curve and the government curve changes the sign of the basis in Europe and the ranking of the regions. For the ruble market the analogous choice is OFZ-PD against the IRS curve on RUONIA or the key rate.
\item
  \textbf{The liquidity of both legs enters the basis.} A model with a single liquidity measure will be misspecified; the result is also sensitive to the way maturities are matched.
\item
  \textbf{Evaluated bond prices bias price discovery.} Transaction prices are available for bonds traded on the Moscow Exchange; this is an advantage that should be used.
\end{enumerate}

\tblguard{5\baselineskip}
\textbf{Transferable: quantitative benchmarks.}

\begin{enumerate}
\def\labelenumi{\arabic{enumi}.}
\setcounter{enumi}{3}
\tightlist
\item
  With mature infrastructure the CDS market has a median of about 46--55 dealer contributors and a bid--ask of about 5 bp; with such parameters CDS lead price discovery in our sample. The deviation of the Russian market from these values is a measurable indicator of its maturity.
\item
  Even in a mature market, a full hedge consumes the credit carry. With the wider bid--ask spreads and costlier margin funding expected at launch, the economics of hedging a ruble portfolio will be worse; this is consistent with a preliminary break-even calculation made before the ruble CDS market appeared: for a ruble corporate portfolio with a spread of 116 bp, weekly rebalancing, a CDS bid--ask of 25 bp and initial margin of 5 \%, the full cost of a CS01 hedge equals the spread income only at a CDS spread of about 25 bp, that is, at a basis of about −91 bp.
\end{enumerate}

\tblguard{5\baselineskip}
\textbf{Not transferable.}

\begin{enumerate}
\def\labelenumi{\arabic{enumi}.}
\setcounter{enumi}{5}
\tightlist
\item
  \textbf{The sign of the basis.} The negative basis of mature markets is sustained by the possibility of buying the bond and protection with repo financing. In the ruble market this mechanism is limited, so the forecast of a positive basis (H2) remains a substantive hypothesis rather than being refuted by the international data.
\item
  \textbf{CDS leadership.} It is observed in a deep dealer CDS market; at the launch of the Russian market, where CDS turnover will be orders of magnitude lower than bond turnover, the opposite is expected (H7).
\end{enumerate}

\tblguard{5\baselineskip}
\textbf{From the history of offshore CDS on Russian issuers (§4.9).}

\begin{enumerate}
\def\labelenumi{\arabic{enumi}.}
\setcounter{enumi}{7}
\tightlist
\item
  \textbf{Sanctions shift the basis through the bond market.} After 2018 the basis of quasi-sovereigns went negative by 28--90 bp, that is, bonds cheapened relative to CDS. For the Moscow Exchange market, where bonds and CDS will trade in the same jurisdiction, this segmentation channel should be weaker. The comparison will be a test of H8 after launch.
\item
  \textbf{The quote source matters more than the quote's availability.} Some of the vendor CDS series on Russian issuers turned out to be model-generated curves that do not respond to events. For the Moscow Exchange market, transaction quotes and firm quotes must be separated from calculated (indicative) values from day one.
\end{enumerate}

\section{7. Limitations}

\begin{enumerate}
\def\labelenumi{\arabic{enumi}.}
\tightlist
\item
  \textbf{The sample is tilted toward large borrowers}: 23 of the 80 selected issuers have no bonds satisfying the selection rules. Financial companies are excluded from the main sample and analyzed separately (§4.8); attrition there is even stronger: bonds passed the selection for only 7 of the 15 European financial issuers.
\item
  \textbf{Survivorship bias at the issue level}: matured bonds are not available in the data; at early dates bonds with a longer remaining maturity are used.
\item
  \textbf{Evaluated rather than transaction bond prices} bias price discovery in favor of CDS and understate hedging effectiveness.
\item
  \textbf{Vendor interpolation of CDS} across maturities is opaque. Dropping it shifts the coefficient on bond bid--ask from −0.31 to −0.13 on the same subsample; the main part of the gap in Table 6 is explained by the change of subsample (§4.7).
\item
  \textbf{Short US CDS history} under the XR clause (since September 2020).
\item
  \textbf{Agency ratings are unavailable}; equity volatility is an incomplete substitute.
\item
  \textbf{Margin and funding in the backtest are assumptions} (2 \% and 4 \%), not data; the interest-rate risk of bonds is assumed to be fully hedged.
\item
  \textbf{Small number of issuers in some estimates}: price discovery covers 23 issuers on daily data and 13 on weekly data; the event study has 84 and 64 events.
\item
  \textbf{H5 was not tested}, as there are no data on margin for individual CDS. \textbf{H8 was tested only in a weakened form} (§4.9): ruble CDS did not exist before the launch on the Moscow Exchange.
\item
  \textbf{The Russian CDS series are few and heterogeneous in quality.} The \texttt{=FN} series do not respond to events and are excluded; the event study rests on one or two series per event and is descriptive. The window was extended from 4 Mar to 31 Mar 2022 so that the window of the 24 Feb 2022 event is complete; this decision was made after the first run and is disclosed here.
\item
  \textbf{The sovereign's offshore basis in 2010--2018 is built on a single bond} in each period, so the shift is estimated with bond fixed effects (§4.9).
\end{enumerate}

\section{8. Conclusions}

In mature CDS markets the basis is systematically different from zero, but its sign depends on the convention: changing the risk-free curve changes the sign of the European basis in 2020--2023 and the ranking of the regions by the size of the basis. The liquidity of both legs enters the basis with the expected signs, although which leg is significant depends on how the measure is constructed. CDS lead price discovery and react to news faster, in both directions, without the hypothesized asymmetry. A CDS hedge reduces the tail risk of a credit portfolio by a third and cuts drawdown by 40 \%, but the full hedge consumes almost all of the credit carry; a partial hedge is a sensible compromise.

The extensions confirm the robustness of the bond-liquidity effect, show that for banks the link between CDS and bonds is mostly systematic, and provide Russia's offshore history: the sanctions of July 2014 and April 2018 widened the sovereign CDS by tens of basis points (after the first sanctions of March 2014 the spread narrowed instead), after the 2018 sanctions quasi-sovereign Eurobonds cheapened relative to CDS, and 2022 was a regime change.

For the Russian market this work offers not ready-made answers but measurable benchmarks and one methodological requirement: the benchmark curve, the liquidity measures and the maturity-matching method must be fixed before trading begins.

\section{Data availability}

We selected issuers and bonds, collected the data and constructed the panels with our own Python code; the models were estimated in Python 3.12 (pandas, statsmodels 0.15, linearmodels 7.1). The paper reports the empirical results in its tables and figures. The underlying market data, instrument identifiers and Python code are not included in this submission. The accompanying Lean source covers the analytical statements described below.

The analytical statements of the paper have been formally verified in Lean~4 with the Mathlib library (16 theorems): the benchmark-switch identity \(\text{Basis}_{gov} - \text{Basis}_{swap} = Z - G\) (§4.1), the decomposition of the CS01-hedge P\&L into the carry gap and \(D\,\Delta\text{Basis}\) (§3.3, §4.6), the variance-reduction bound \(VR \le \rho^2\), where \(\rho\) is the correlation between the position and the hedge leg (§4.6), the properties of the Gonzalo--Granger share (§3.3, §4.4) and the arithmetic the text performs on table values; the code is provided. The empirical estimates (coefficients, t-statistics, shares, medians) are computational results and are not formally verified.

\section*{Use of generative AI}

The author used Claude Science (Anthropic) to assist with drafting, editing and translation; developing the methodology and proofs; and writing code and performing calculations. The author takes responsibility for the content of this work.

\tblguard{8\baselineskip}
\section{References}

\begin{enumerate}
\def\labelenumi{\arabic{enumi}.}
\tightlist
\item
  Bai, J., Collin-Dufresne, P. (2019). The CDS-Bond Basis. \emph{Financial Management}, 48(2), 417--439. \url{https://doi.org/10.1111/fima.12252}
\item
  Blanco, R., Brennan, S., Marsh, I.W. (2005). An Empirical Analysis of the Dynamic Relation between Investment-Grade Bonds and Credit Default Swaps. \emph{The Journal of Finance}, 60(5), 2255--2281. \url{https://doi.org/10.1111/j.1540-6261.2005.00798.x}
\item
  Bongaerts, D., de Jong, F., Driessen, J. (2011). Derivative Pricing with Liquidity Risk: Theory and Evidence from the Credit Default Swap Market. \emph{The Journal of Finance}, 66(1), 203--240. \url{https://doi.org/10.1111/j.1540-6261.2010.01630.x}
\item
  Duffie, D. (1999). Credit Swap Valuation. \emph{Financial Analysts Journal}, 55(1), 73--87. \url{https://doi.org/10.2469/faj.v55.n1.2243}
\item
  Fontana, A., Scheicher, M. (2016). An analysis of euro area sovereign CDS and their relation with government bonds. \emph{Journal of Banking \& Finance}, 62, 126--140. \url{https://doi.org/10.1016/j.jbankfin.2015.10.010}
\item
  Friewald, N., Jankowitsch, R., Subrahmanyam, M.G. (2012). Illiquidity or credit deterioration: A study of liquidity in the US corporate bond market during financial crises. \emph{Journal of Financial Economics}, 105(1), 18--36. \url{https://doi.org/10.1016/j.jfineco.2012.02.001}
\item
  Gârleanu, N., Pedersen, L.H. (2011). Margin-based Asset Pricing and Deviations from the Law of One Price. \emph{Review of Financial Studies}, 24(6), 1980--2022. \url{https://doi.org/10.1093/rfs/hhr027}
\item
  Gonzalo, J., Granger, C.W.J. (1995). Estimation of Common Long-Memory Components in Cointegrated Systems. \emph{Journal of Business \& Economic Statistics}, 13(1), 27--35. \url{https://doi.org/10.1080/07350015.1995.10524576}
\item
  Hasbrouck, J. (1995). One Security, Many Markets: Determining the Contributions to Price Discovery. \emph{The Journal of Finance}, 50(4), 1175--1199. \url{https://doi.org/10.1111/j.1540-6261.1995.tb04054.x}
\item
  Hull, J., Predescu, M., White, A. (2004). The relationship between credit default swap spreads, bond yields, and credit rating announcements. \emph{Journal of Banking \& Finance}, 28(11), 2789--2811. \url{https://doi.org/10.1016/j.jbankfin.2004.06.010}
\item
  Longstaff, F.A., Mithal, S., Neis, E. (2005). Corporate Yield Spreads: Default Risk or Liquidity? \emph{The Journal of Finance}, 60(5), 2213--2253. \url{https://doi.org/10.1111/j.1540-6261.2005.00797.x}
\item
  Nashikkar, A., Subrahmanyam, M.G., Mahanti, S. (2011). Liquidity and Arbitrage in the Market for Credit Risk. \emph{Journal of Financial and Quantitative Analysis}, 46(3), 627--656. \url{https://doi.org/10.1017/S002210901100007X}
\item
  Norden, L., Weber, M. (2009). The Co-movement of Credit Default Swap, Bond and Stock Markets. \emph{European Financial Management}, 15(3), 529--562. \url{https://doi.org/10.1111/j.1468-036X.2007.00427.x}
\item
  Petersen, M.A.~(2009). Estimating Standard Errors in Finance Panel Data Sets. \emph{Review of Financial Studies}, 22(1), 435--480. \url{https://doi.org/10.1093/rfs/hhn053}
\item
  Zhu, H. (2006). An Empirical Comparison of Credit Spreads between the Bond Market and the Credit Default Swap Market. \emph{Journal of Financial Services Research}, 29(3), 211--235. \url{https://doi.org/10.1007/s10693-006-7626-x}
\end{enumerate}

\end{document}